\documentclass[letterpaper,journal]{IEEEtran}

\usepackage{amsmath,amssymb,amsfonts}
\usepackage{graphicx}
\usepackage{booktabs}
\usepackage{cite}
\usepackage{textcomp}
\usepackage{url}
\usepackage{hyperref}
\def\BibTeX{{\rm B\kern-.05em{\sc i\kern-.025em b}\kern-.08em
    T\kern-.1667em\lower.7ex\hbox{E}\kern-.125emX}}

\begin{document}
%\ninept
\title{SAVSEN: Multi-channel Audio-Visual Speech Enhancement for Spatial Audio with Wearable Arrays}

\author{Danielle~Yaffe, Ferdinand~Campe,
Dorothea~Kolossa, and Boaz~Rafaely%
\thanks{This work was funded by Deutsche Forschungsgemeinschaft (DFG, German Research Foundation) -- Project number KO3434/9-1.}%
\thanks{D. Yaffe and B. Rafaely are with the School of Electrical and Computer Engineering, Ben-Gurion University of the Negev, Israel.}%
\thanks{F. Campe and D. Kolossa are with Electronic Systems of Medical Engineering, Technische Universit\"at Berlin, Germany.}
}

% make the title area
\maketitle

% IEEE disclosure for preprint
\begin{center}
\footnotesize
This work has been submitted to the IEEE for possible publication.
Copyright may be transferred without notice, after which this
version may no longer be accessible.
\end{center}
\begin{abstract}

Wearable and immersive audio systems increasingly rely on multiple microphones to capture and reproduce realistic acoustic scenes, for natural listening experiences in communication, augmented reality, and virtual reality. In such applications, speech enhancement must suppress interfering speakers while retaining the spatial information required for accurate spatial reproduction. This becomes particularly challenging in low-SNR, multi-speaker conditions, where audio-only enhancement methods struggle. Audio-visual speech enhancement (AVSE) provides complementary information, as visual speech cues remain robust to acoustic interference. However, existing approaches are not designed to preserve spatial cues at the output. We propose the Spatial Audio-Visual Speech Enhancement Network (SAVSEN), a multi-channel framework for wearable microphone arrays that combines spectral features, inter-channel phase differences, and target-speaker visual features to reconstruct target speech across all microphone channels. The method is evaluated on the seven-microphone MAVe database under reverberant multi-speaker conditions from $-10\,$dB to $5\,$dB SNR, at microphone and binaural outputs. SAVSEN consistently improves speech enhancement performance across SNR levels. At $-10\,$dB SNR, SAVSEN improves SI-SDR by approximately $10.0\,$dB over the noisy input and by $2.3\,$dB over the audio-only baseline. Spatial cues are also improved relative to the noisy input, with interaural level difference (ILD) and interaural coherence errors reduced across all SNR levels. An ablation study examines SAVSEN’s architectural choices and their effects on enhancement performance and spatial-cue preservation while a separate target-direction analysis demonstrates robustness to directional mismatch. These findings demonstrate the effectiveness of audio-visual processing for spatial speech enhancement with wearable arrays.
\end{abstract}

\section{Introduction}
\label{sec:intro}
\IEEEPARstart{S}{patial} audio has become increasingly important in telecommunications, virtual reality (VR), augmented reality (AR), and hearing-aid applications, where accurate reproduction of three-dimensional auditory scenes is required for natural and immersive listening.
%Spatial audio enables listeners to perceive the direction, distance, and spatial extent of sound sources, thereby enhancing immersion and situational awareness 
\cite{rafaely2022spatial, An_overview_of_machine_learning}. 
%Accurate spatial reproduction relies on high-quality multi-channel recordings, 
However, speech signals recorded by these systems are often degraded by competing speakers and background noise.
%, and other acoustic distortions. These issues are further complicated in commercial products where audio is captured by a limited number of microphones and dynamic array configurations (e.g., cell phones, wearable devices) \cite{madmoni2021binaural, kalkhorani2023time}. 
Consequently, speech enhancement (SE) becomes an essential component of spatial audio processing.

Early spatial audio SE relied on classical multi-channel signal processing techniques \cite{cornelis2010performance, hadad2016extensions, koutrouvelis2017binaural}. Unlike traditional single-channel SE algorithms that output a monaural signal and inevitably discard all spatial information \cite{boll2003suppression, ephraim1984speech, scalart1996speech, wang_ideal_2005}, these binaural and multi-microphone approaches specifically aim to reduce background noise while preserving essential acoustic spatial cues at the output. SE tailored to Ambisonics signals \cite{rafaely2015fundamentals}, that preserve spatial information more effectively, has also been proposed
% but requires spherical microphone array configurations that are less applicable in edge devices. Several methods try to relax this constraint and reconstruct the accurate binaural signals 
%\cite{madmoni2021binaural}
\cite{lugasi2022spatial, herzog2020direction}.  More recent studies of spatial audio SE and separation incorporated deep neural networks (DNNs), 
%exploiting the multi-channel information available in spatial audio recordings \cite{togami2024real, pandey2022tparn}. Some approaches explicitly incorporated spatial cues, such as inter-channel phase differences (IPDs), and source-related spatial features, to improve SE and speech separation performance \cite{yu2021audio, jiang2022egocentric, shao2022multi}. 
%[brafaely: Also this point may not be in the direct path of our "story" ]However, in many of these methods, spatial information is primarily used to improve separation or mask estimation, while preservation of the output spatial cues is not the central objective. 
employing transformer-based architectures  \cite{herzog2022ambisep, herzog2023ambisep}, convolutional \cite{tokala2024binaural, han2020real} and recurrent neural networks \cite{wang2026speech, togami2024real}. Despite showing promising spatial information preservation while performing speech enhancement, 
%these methods remain sensitive to diffuse noise, spatial overlap between sources, and assumptions regarding the acoustic environment. 
as the signal-to-noise ratio (SNR) decreases, speech enhancement performance degrades, making speech enhancement for spatial audio highly challenging.

In contrast to audio data, visual information (e.g., lip movements, facial expressions) is robust to acoustic noise and has been shown to improve SE in low-SNR conditions \cite{mehrish2023review, sumby1954visual, visualvoice_paper, abdelaziz2013twin, ephrat2018looking}. Audio and visual streams are typically encoded separately and fused via concatenation or attention mechanisms, including multi-head, factorized, or graph-based attention, to capture inter-modal dependencies \cite{gu2020multi, wahab2024multi, montesinos2022vovit}. The resulting fused features are then used to estimate complex time-frequency masks or directly reconstruct clean time-domain waveforms. Transformer-based models, including dual-stream and graph-enhanced variants, have shown strong performance across AV tasks, while convolutional and recurrent architectures remain widely used \cite{visualvoice_paper, yang2022visual, shi22c_interspeech, akbari2021vatt}. Recently, inter-microphone phase differences (IPDs), spatial embeddings, and directional cues are incorporated into the AV pipeline \cite{yu2021audio, li2023audio, wahab2024multi, wu2025multimodal}. Although these studies clearly highlight the benefit of using multi-channel audio or multi-channel features in addition to visual information, their main goal is automatic speech recognition and not human perception or spatial audio reproduction. Therefore, they are not designed to preserve spatial cues in the enhanced signals. 

Despite recent progress, robust enhancement of multi-channel recordings while preserving spatial fidelity remains an open challenge, particularly for wearable microphone arrays operating in low-SNR and multi-speaker environments. This work proposes the Spatial Audio-Visual Speech Enhancement Network (SAVSEN), a multi-channel AV speech enhancement (AVSE) framework for spatial audio applications that jointly exploits microphone-array signals, inter-channel spatial features, and target-speaker visual information. The framework enhances the complete microphone-array recording rather than a single reference channel, enabling subsequent binaural reproduction while maintaining the spatial characteristics of the acoustic scene. Experiments on both microphone-array and binaural signals show improved speech quality and intelligibility due to the visual information, together with better preservation of spatial cues particularly under challenging acoustic conditions. The main contributions of this work are:
\begin{itemize}
\item The development of SAVSEN, a multi-channel AVSE framework that jointly exploits audio spectral information, microphone-array spatial features, and target-speaker lip and facial movements to reconstruct the complete microphone-array target signal for spatial audio reproduction.
\item A comprehensive evaluation on the seven-microphone MAVe wearable-array configuration at both the microphone and binaural outputs, demonstrating the benefit of visual conditioning for speech enhancement, particularly under low-SNR conditions, while explicitly assessing preservation of binaural spatial cues.
\item A systematic analysis of the architectural design and spatial robustness of SAVSEN, examining alternative spatial representations, channel-processing strategies, and waveform objectives, together with the effect of speaker positioning through interferer-proximity and target-direction studies. The analysis exposes the trade-offs between enhancement performance, spatial fidelity, and model complexity.
\end{itemize}

\section{System Model}
\label{sec:system_model}
Consider a microphone array consisting of $M$ microphones that records sound signals in an environment with $I$ speakers. The speech source signals are denoted by $s_i(t),\ i\in\{1,\ldots,I\}$, where $t$ denotes time. A single target speaker is denoted by $i=1$ without loss of generality. Further assuming that the speakers are recorded in a room, we denote the room impulse response (RIR) from the $i$-th speaker to the $m$-th microphone by $h_{i,m}$. The signal at microphone $m$ due to speaker $i$ can therefore be formulated as $x_{i,m}(t) = s_i(t) \ast h_{i,m}(t)$, where $\ast$ denotes the convolution operation. Summing over all speaker contributions and accounting for additive sensor noise $n_m(t)$, the observed signal at microphone $m$ can be described as:
\begin{equation}
\begin{aligned}
y_m(t) &= x_{1,m}(t) + \sum_{i=2}^{I} x_{i,m}(t) + n_m(t)
\end{aligned}
\end{equation}
where $m\in\{1,\ldots,M\}$.

The signal captured by the microphones can also be written in vector form as $\boldsymbol{y}(t) = [y_{1}(t),\ldots,y_{M}(t)]^\mathsf{T}$ where $\mathsf{T}$ denotes the transpose operator. Similarly, the interference-free microphone observations due solely to the target speaker are compactly written in vector form as $\boldsymbol{x}_1(t) = [x_{1,1}(t),\ldots,x_{1,M}(t)]^\mathsf{T}$. 
The microphone array signals are accompanied by video signals representing face and lip movements of the target speaker denoted by $\boldsymbol{v}_1(k)\in\mathbb{R}^{P_\mathrm{v}}$, where $k$ %$k\in\{1,\ldots,K\}$ 
is the video-frame index and $P_\mathrm{v}$ denotes the number of pixels. 
% We map video frame index $k$ to a shared time domain via 
% \begin{equation}
% k = \left\lfloor \frac{t}{T/K} \right\rfloor
% \end{equation}
% where $T$ denotes the total number of audio samples.

The objective of multi-channel AVSE for spatial audio is to estimate the target speaker's signal at all microphone channels, $\boldsymbol{x}_1(t)$, while leveraging visual information and preserving the room effects and spatial information necessary for accurate binaural reproduction. Let $\hat{\boldsymbol{x}}_1(t)=[\hat{x}_{1,1}(t),\ldots,\hat{x}_{1,M}(t)]^\mathsf{T}$ denote the estimated multi-channel target signal. Therefore, the enhancement model $\mathcal{F}$, operating in the short-time Fourier transform (STFT) domain, estimates a complex ideal ratio mask (cIRM) \cite{williamson2015complex} from the noisy multi-channel observation accompanied by target visual information:
\begin{equation}
    \boldsymbol{M}_1(f,\tau) = \mathcal{F}\left(f,\tau,k;\boldsymbol{Y}(f,\tau), \boldsymbol{v}_{1}(k)\right),
\end{equation}
where $\boldsymbol{Y}(f,\tau) = [Y_1(f,\tau),\ldots,Y_M(f,\tau)]^\mathsf{T}$ is the STFT of the microphone array observation $\boldsymbol{y}(t)$ and $\boldsymbol{M}_1(f,\tau) = [M_{1,1}(f,\tau),\ldots,M_{1,M}(f,\tau)]^\mathsf{T}$ comprises the estimated target cIRMs for each microphone channel. The estimated target signal at each microphone channel is then obtained by applying the predicted cIRM via element-wise complex 
multiplication in the STFT domain, followed by an inverse STFT (ISTFT):
\begin{equation}
    \hat{x}_{1,m}(t) = \mathrm{ISTFT}\{M_{1,m}(f,\tau) \cdot Y_m(f,\tau) \},
\label{eq:signal_reconstruction}
\end{equation}
where $\cdot$ denotes element-wise complex multiplication. 

The enhanced microphone signals $\hat{\boldsymbol{x}}_1(t)$ are subsequently passed through a binaural rendering stage based on the binaural signal matching (BSM) method \cite{lior2020beamforming}. Unlike traditional approaches such as High Order Ambisonics (HOA), BSM directly estimates binaural signals from microphone array measurements by applying a set of optimal filters to the array signals. Formally, the left- and right-ear signals are obtained as:
\begin{equation}
    \hat{p}_{1}^{\mathrm{L/R}}(t) = \sum_{m=1}^{M} w_m^{\mathrm{L/R}}(t) \ast \hat{x}_{1,m}(t).
\end{equation}
where $w_m^{\mathrm{L/R}}(t)$ are the BSM filters optimized to match the target binaural signals at each ear. For more details, we refer the reader to \cite{lior2020beamforming}. The resulting signals $\hat{p}_{1}^{\mathrm{L}}(t)$ and $\hat{p}_{1}^{\mathrm{R}}(t)$ constitute the final enhanced spatially rendered output, ready for listening and perceptual evaluation.

\section{Proposed Method}
\label{sec:proposed_method}

\begin{figure*}[!t]
\centering
    \includegraphics[
    width=\textwidth,
    trim=0 12mm 0 0,
    clip]{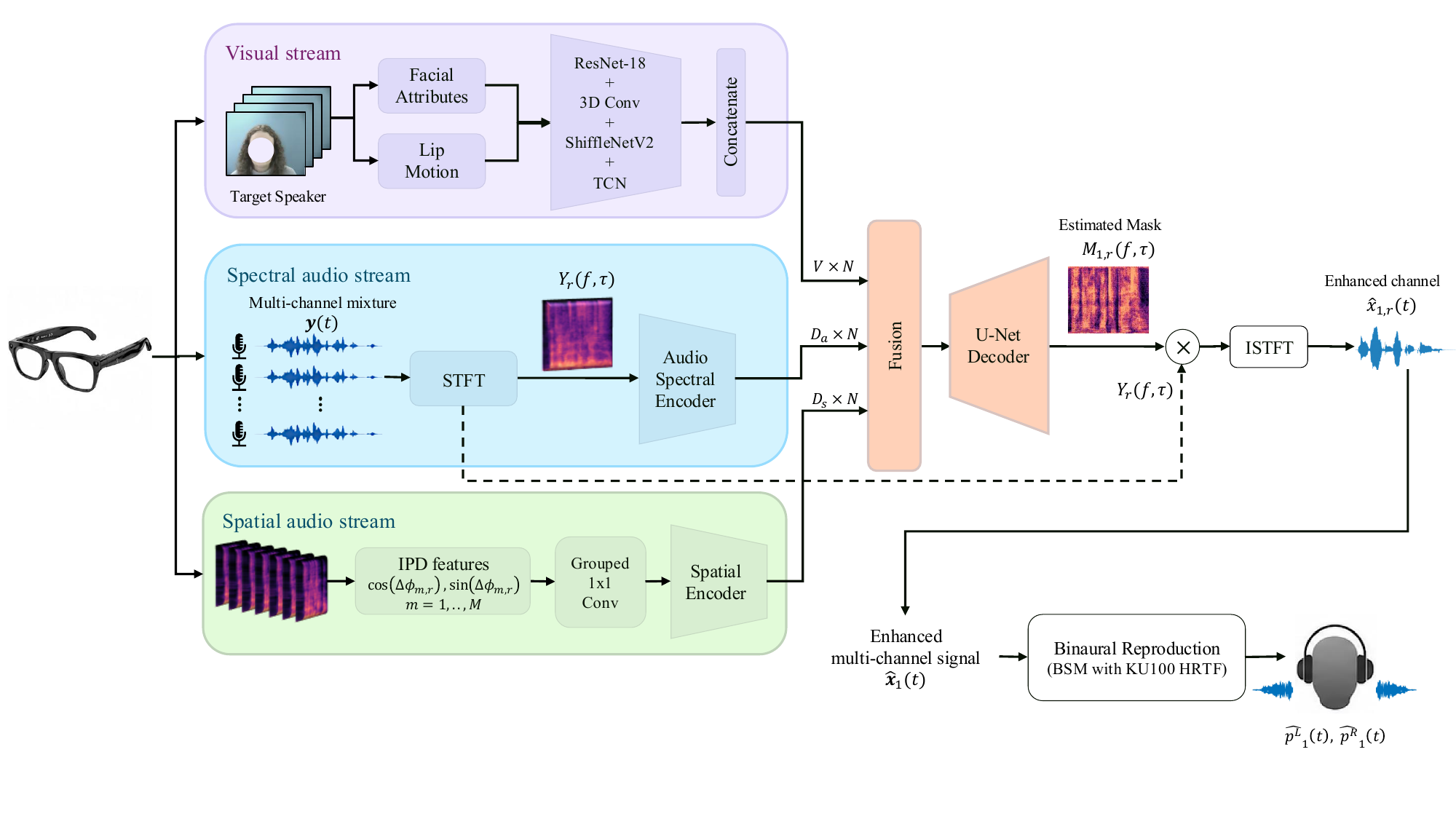}
    \caption{Proposed multi-channel AVSE for spatial audio framework. The model processes the microphone array signals $\boldsymbol{y}(t)$. The selected channel $r$ is processed through an audio spectral stream, while IPD features are extracted from the spectrogram of the full microphone array $\boldsymbol{Y}(f,\tau)$ and processed by an audio spatial stream. Two visual feature types are extracted from the target speaker, i.e., facial attributes and lip motion, then encoded and fused with the spectral and spatial representations to estimate a complex mask $\hat{M}_{1,r}(f,\tau)$. This process is sequentially applied for $r=1,\ldots,M$ to reconstruct the enhanced multi-channel target signal. The enhanced multi-channel signal is used to reproduce the binaural signals $\hat{p}_{1}^{\mathrm{L}}(t)$ and $\hat{p}_{1}^{\mathrm{R}}(t)$ using the binaural reproduction block.}
    \label{fig:proposed_method}
\end{figure*}

The proposed SAVSEN framework builds on the VisualVoice architecture \cite{visualvoice_paper}, developed for single-channel AV speech separation, and adapts it to multi-channel AVSE for spatial audio. VisualVoice employs an encoder-decoder architecture that uses visual speech cues of the target speakers to guide speech separation. In this work, the model is reformulated for channel-aware multi-stream enhancement. Instead of estimating a single speech signal, the proposed model estimates the target speaker signal for all microphone channels. This is achieved by combining an audio stream, a multi-channel spatial stream, and a visual stream. The audio stream models the spectral content of a microphone channel being enhanced, while the spatial stream encodes inter-channel relationships extracted from the full microphone array observation, for realistic and accurate binaural reproduction. Visual information provides valuable information on the target speaker characteristics especially in noisy scenarios. 
The system is designed to reconstruct the target speech signal at each microphone channel to obtain an enhanced multi-channel representation, which is subsequently rendered to binaural signals. The entire system is outlined in Fig.~\ref{fig:proposed_method}. The implementation of SAVSEN is publicly available online.\footnote{\url{https://github.com/danielleyaffe1/SAVSEN}}

\subsection{Multimodal Data Streams}
\label{sec:multimodal_data_streams}

\subsubsection*{Spectral audio stream}
The spectral audio stream receives the complex spectrogram of the selected microphone channel to be enhanced. For a selected channel $r$, the input is given by the real and imaginary components of $Y_r(f,\tau)$, resulting in an input tensor of dimension $2 \times F \times T$, where $F$ and $T$ denote the frequency and time dimensions of the STFT representation. This channel input is processed by a U-Net encoder that extracts a compact spectral representation of the selected microphone signal. The encoder produces an audio feature map with $D_a \times N$ dimensions. 

\subsubsection*{Spatial audio stream}
In parallel, the spatial stream leverages the full microphone array observation. Specifically, we define a pre-processing step that extracts inter-channel phase-difference (IPD) \cite{chen2018multi}. Given the following STFT signal representation,
\begin{equation}
Y(f,\tau)=|Y(f,\tau)|e^{j\phi(f,\tau)},
\end{equation}
the IPD between a microphone channel $m$ and the selected channel $r$ is defined as:
\begin{equation}
\Delta\phi_{m,r}(f,\tau)=\phi_m(f,\tau)-\phi_r(f,\tau).
\end{equation}
To avoid phase-wrapping discontinuities, each IPD is represented using its cosine and sine components, $\cos(\Delta\phi_{m,r}(f,\tau))$ and $\sin(\Delta\phi_{m,r}(f,\tau))$, respectively. The spatial input therefore consists of $2M$ feature maps corresponding to all microphone channels relative to channel $r$, including the self-pair $m=r$, where $\Delta\phi_{r,r}(f,\tau)=0$, yielding $\cos(0)=1$ and $\sin(0)=0$. This pair acts as an implicit channel indicator, allowing the network to identify the channel currently selected for enhancement without additional information. The IPD feature tensor of dimensions $2M \times F \times T$ is processed by a convolutional neural network (CNN), in a framework motivated by \cite{shubo2023spatial, gu2020multi}. Each $(\cos(\Delta\phi_{m,r}),\sin(\Delta\phi_{m,r}))$ pair is first processed by a grouped $1\times1$ convolution, followed by batch normalization and a nonlinear activation. This design is intended to learn a local representation for each microphone pair before allowing information to be combined across pairs in subsequent convolutional layers. The resulting pair-wise embeddings are then passed through a convolutional encoder with frequency pooling, producing a spatial representation with $D_s \times N$ dimensions aligned with the bottleneck dimension of the additional streams.

\subsubsection*{Visual stream}
The visual stream follows the VisualVoice design and consists of two branches: a lip-motion encoder and a facial-attribute encoder. Mouth regions of interest are processed by a 3D convolutional layer followed by a ShuffleNetV2 \cite{ma2018shufflenet} and a temporal convolutional network (TCN), producing a time-dependent lip-motion feature map of dimension $V_l \times N$. In parallel, a ResNet-18 \cite{he2016deep} extracts a facial embedding of dimension $V_f$ from a single face image. The lip-motion features provide dynamic information related to speech articulation, whereas the facial embedding provides a speaker-dependent prior on the expected vocal attributes. The two visual representations are concatenated to form the visual feature map used to condition the enhancement process.

\subsection{Fusion and Decoding}
\label{sec:fusion_and_decoding}
The encoded spectral, spatial, and visual representations described in Section~\ref{sec:multimodal_data_streams} are concatenated at the bottleneck of the U-Net decoder. The decoder then predicts a cIRM using architectural layers symmetric to those in the audio encoder. Specifically, the decoder mirrors the encoder using transposed convolutions, including skip connections. An additional convolutional projection layer is applied after the first up-convolutional stage to reduce the large channel dimensionality introduced by the multi-modal bottleneck. 
%Skip connections from each encoder stage are concatenated with the corresponding decoder feature maps, allowing fine spectral details from the selected microphone channel to be retained during mask estimation.

For a selected channel $r$, the decoder outputs the real and imaginary components of the mask $\hat{M}_{1,r}(f,\tau)$, which is applied to the noisy STFT $Y_r(f,\tau)$ as described in Eq.~\eqref{eq:signal_reconstruction}. The same masking network is applied for $r=1,\ldots,M$, yielding the enhanced multi-channel target signal $\hat{\boldsymbol{x}}_1(t)$.

This formulation allows the model to share parameters across microphone channels while conditioning each estimate on the spectral content of the selected channel, the spatial information extracted from the full array and the target visual features. As a result, the network reconstructs the complete multi-channel target signal for binaural reproduction.

\subsection{Binaural Reproduction}
\label{sec:binaural_reproduction}
The enhanced microphone-array signals are rendered to binaural signals using the BSM framework described in Section~\ref{sec:system_model}. In this work, we use HRTFs measured with a Neumann KU100 dummy-head manikin over $L$ directions on a Lebedev grid \cite{bernschutz2013spherical}. Since the HRTF set is measured on a dummy head, the effect of the head is explicitly accounted for in the binaural rendering. The binaural signals are designed to preserve the spatial information in the multi-channel signals during listening.

\subsection{Training Objective}
\label{sec:training_objective}

The training objective combines mask-domain and waveform-domain reconstruction with audio-visual constraints. The cIRM prediction loss, $\mathcal{L}_{\mathrm{cIRM}}$, minimizes the error between the predicted and ground-truth complex masks for the selected microphone channel. Following the mix-and-separate formulation in \cite{visualvoice_paper}, the cross-modal matching loss $\mathcal{L}_{\mathrm{AV}}$ relates the separated speech and visual representations of the target speaker, while the speaker consistency loss $\mathcal{L}_{\mathrm{cons}}$ constrains representations obtained from different mixtures containing the same source. Additionally a waveform reconstruction loss is applied to each estimated microphone signal. Specifically, a signal-to-distortion ratio (SDR) based loss, $\mathcal{L}_{\mathrm{SDR}}$, is computed after mask application and ISTFT, providing direct supervision of the reconstructed waveform. The complete objective is

\begin{equation}
    \mathcal{L} =
    \lambda_{1}\mathcal{L}_{\mathrm{cIRM}} +
    \lambda_{2}\mathcal{L}_{\mathrm{SDR}} +
    \lambda_{3}\mathcal{L}_{\mathrm{AV}} +
    \lambda_{4}\mathcal{L}_{\mathrm{cons}}.
\end{equation}
where $\lambda_1$, $\lambda_2$, $\lambda_3$, and $\lambda_4$ control the contribution of the individual loss terms and are set empirically. While the loss formulation encourages accurate reconstruction of each microphone channel, spatial cue preservation is evaluated explicitly using inter-channel spatial metrics.

\subsection{Training and Inference}
\label{sec:training_and_inference}

Training follows the mix-and-separate paradigm \cite{ephrat2018looking}, in which mixtures are generated from different training samples and the corresponding target signals are available for supervision. Unlike \cite{ephrat2018looking}, where the mixture is amplitude-normalized after summation, no mixture-level amplitude normalization is applied in our training procedure. This retains the relative amplitude differences across microphone channels, which are important for subsequent binaural reproduction. During training, the channel to be enhanced is randomly selected and used as the reference channel. This exposes the model to all microphone channels and allows the same set of model parameters to be applied to all channels sequentially during inference. 

\section{Variations of the Proposed Method}
\label{sec:variations}

To study the importance of each design component, we define several model variants. These variants differ in their spatial representation, reference-channel strategy, and waveform reconstruction loss.

\textbf{Proposed: SAVSEN.} This is the proposed model as detailed in the sections above, where the model is designed with a dynamic channel reference, i.e.~the reference channel can be any one of the input channels at both training and inference.

\textbf{SAVSEN-fullSTFT.}
This is an ablation of the proposed method where multi-channel STFT features replace the IPD-based spatial representation. The spatial stream receives the real and imaginary STFT components of the microphone signals rather than explicit phase-difference features. This configuration evaluates whether compact IPD features are beneficial compared with using full complex multi-channel spectra as input for the audio spatial stream.

\textbf{SAVSEN-ChannelSpecific.}
In this variant, 
%provides an intermediate configuration between the single-channel baseline and the proposed dynamic-reference multi-channel model. For each audio channel, 
the selected microphone signal $Y_r(f,\tau)$ is constant, and the IPD features are computed relative to channel $r$. A model is then trained to enhance that channel. Since the selected channel is fixed, the spatial input contains $M-1$ IPD pairs, excluding the self-pair, leading to an overall number of $M$ channel-dedicated models. This variant evaluates the effect of dedicating a separate network model to each microphone, without employing the dynamic channel reference strategy.

\textbf{SAVSEN-noSDR.}
This is an ablation of the proposed method where the waveform reconstruction loss, $\mathcal{L}_{\mathrm{SDR}}$, is omitted. It is used to evaluate the effect of the waveform optimization on speech enhancement performance and spatial cue preservation.

\textbf{SAVSEN-SISDR.}
This is an ablation of the proposed method where the scale-invariant signal-to-distortion ratio (SI-SDR) loss is used, replacing the SDR loss in the proposed method. It is used to evaluate the effect of scale-invariant waveform optimization on speech enhancement performance and spatial cue preservation.

\section{Performance Metrics}
\label{performance_metrics}

To evaluate enhancement performance, we employ several metrics to quantify signal reconstruction, speech intelligibility and quality, and spatial cue preservation, as follows.

SI-SDR evaluates the distortion for each channel in the multi-channel signal domain. Given an estimated signal $\hat{x}$ and a reverberant target signal $x$, SI-SDR is defined as \cite{le2019sdr}:
\begin{equation}
\mathrm{SI\text{-}SDR} = 10 \log_{10}
\left(
\frac{\|\alpha x\|^2}
{\|\hat{x} - \alpha x\|^2}
\right),
\quad
\alpha = \frac{\langle \hat{x}, x \rangle}{\|x\|^2}.
\end{equation}
where $\alpha x$ denotes the projection of the estimated signal onto the target signal. SI-SDR measures reconstruction fidelity while remaining invariant to global scaling. 
% SDR is defined as:
% \begin{equation}
% \mathrm{SDR} = 10 \log_{10}
% \left(
% \frac{\|x\|^2}
% {\|\hat{x}-x\|^2}
% \right),
% \end{equation}
% and therefore penalizes both waveform distortion and scale mismatch. This distinction is relevant in the multi-channel setting, where relative signal levels across channels contribute to spatial cues such as interaural level differences (ILD).

The Short-Time Objective Intelligibility (STOI) \cite{taal2011algorithm}, and Perceptual Evaluation of Speech Quality (PESQ) \cite{rix2001perceptual} scores estimate speech intelligibility by measuring the correlation between short-time temporal envelopes of clean and enhanced speech, and perceptual speech quality by modeling human auditory perception, respectively. For both, higher values mean higher estimated intelligibility and quality. These metrics are also employed for binaural signals, using the clean reverberant binaural signals as reference, with the results averaged across the left- and right-ear signals. 

Spatial cue preservation in the binaural signal domain, related to spatial perception, is also evaluated. The metrics are derived from the second-order statistics of the left- and right-ear signals. Let the binaural STFT vector be $\boldsymbol{p}(f,\tau)=[p^L(f,\tau),p^R(f,\tau)]^\mathsf{T}$, computed as described in Section~ \ref{sec:proposed_method}. The frequency-dependent spatial covariance matrix is given by
\begin{equation}
\boldsymbol{R}(f) = \mathbb{E}_{\tau}\!\left[\boldsymbol{p}(f,\tau)\boldsymbol{p}^H(f,\tau)\right] = \begin{bmatrix}
R_{LL}(f) & R_{LR}(f) \\
R_{RL}(f) & R_{RR}(f)
\end{bmatrix}.
\end{equation}
where $(\cdot)^H$ denotes the Hermitian transpose and $\mathbb{E}_{\tau}[\cdot]$ denotes temporal averaging over STFT frames. The diagonal terms $R_{LL}(f)$ and $R_{RR}(f)$ represent the power spectral densities at the left and right ears, respectively, whereas $R_{LR}(f)$ describes their cross-power spectral density.
From this formulation, two binaural measures are extracted, following \cite{vilkamo2017time}. 

The interaural level difference (ILD) captures the relative energy difference between the binaural channels and is an important spatial cue associated with the perceived direction of a sound source. It is defined as:
\begin{equation}
\mathrm{ILD}(f)=10\log_{10}\left(\frac{R_{LL}(f)}{R_{RR}(f)}\right).
\end{equation}
Second, the interaural coherence (IC),
\begin{equation}
\mathrm{IC}(f)=
\frac{\left|R_{LR}(f)\right|}
{\sqrt{R_{LL}(f)\,R_{RR}(f)}}
\end{equation}
measures the degree of correlation between the left- and right-ear signals. It is related to perceptual attributes including perceived source width, diffuseness, and auditory envelopment \cite{vilkamo2017time}.
% Lastly, the Binaural Mean Spectrum (BMS) evaluates the reproduced frequency-dependent energy, corresponding to perceived coloration and loudness:
% \begin{equation}
% \mathrm{BMS}(f) =
% 10 \log_{10}
% \left(
% \frac{R_{LL}(f)+R_{RR}(f)}{2}
% \right).
% \end{equation}
% %
% Lastly, the interaural time difference (ITD) provides a cue for sound-source localization in the horizontal plan and is derived through:
% \begin{equation}
% \mathrm{ITD}(f)=
% \frac{\arg\!\left(R_{LR}(f)\right)}{2\pi f},
% \end{equation}
For each measure, spatial cue preservation is evaluated by computing the root-mean-square error (RMSE) between the frequency-dependent values obtained from the enhanced and reference covariance matrices, averaged across frequency bins. ILD error is evaluated over $2$--$8$~kHz, corresponding to the frequency region used for the level-based binaural cue evaluation.
% and ITD error up to $800$~Hz to reduce phase-wrapping ambiguity. 
Lower RMSE values indicate closer agreement with the reference binaural signals and therefore better preservation of binaural cues.

\section{Experimental Study}
\label{sec:experimental_study}

This study evaluates the performance of the proposed method under various conditions, compared to the baseline and variants as detailed in Sections~\ref{sec:proposed_method} and~\ref{sec:variations}.

\begin{figure}[!t]
\begin{minipage}[b]{1.0\linewidth}
  \centering
  \centerline{\includegraphics[width=0.7\textwidth]{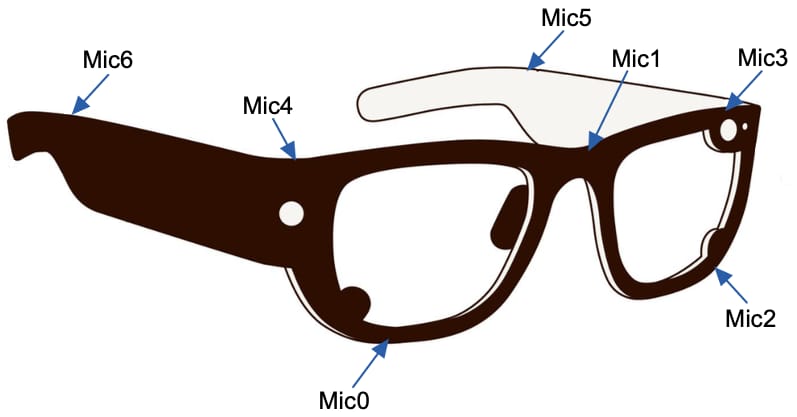}}
\end{minipage}
\caption{Illustration of microphone locations on the Project Aria device, adapted from the Project Aria user manual (Apache 2.0 license) \cite{engel2023project}}
\label{fig:aria_v1_microphone_grid}
\end{figure}

\subsection{Dataset}
\label{sec:dataset}
\begin{figure}[!t]
\begin{minipage}[b]{1.0\linewidth}
  \centering
  \centerline{\includegraphics[width=\textwidth]{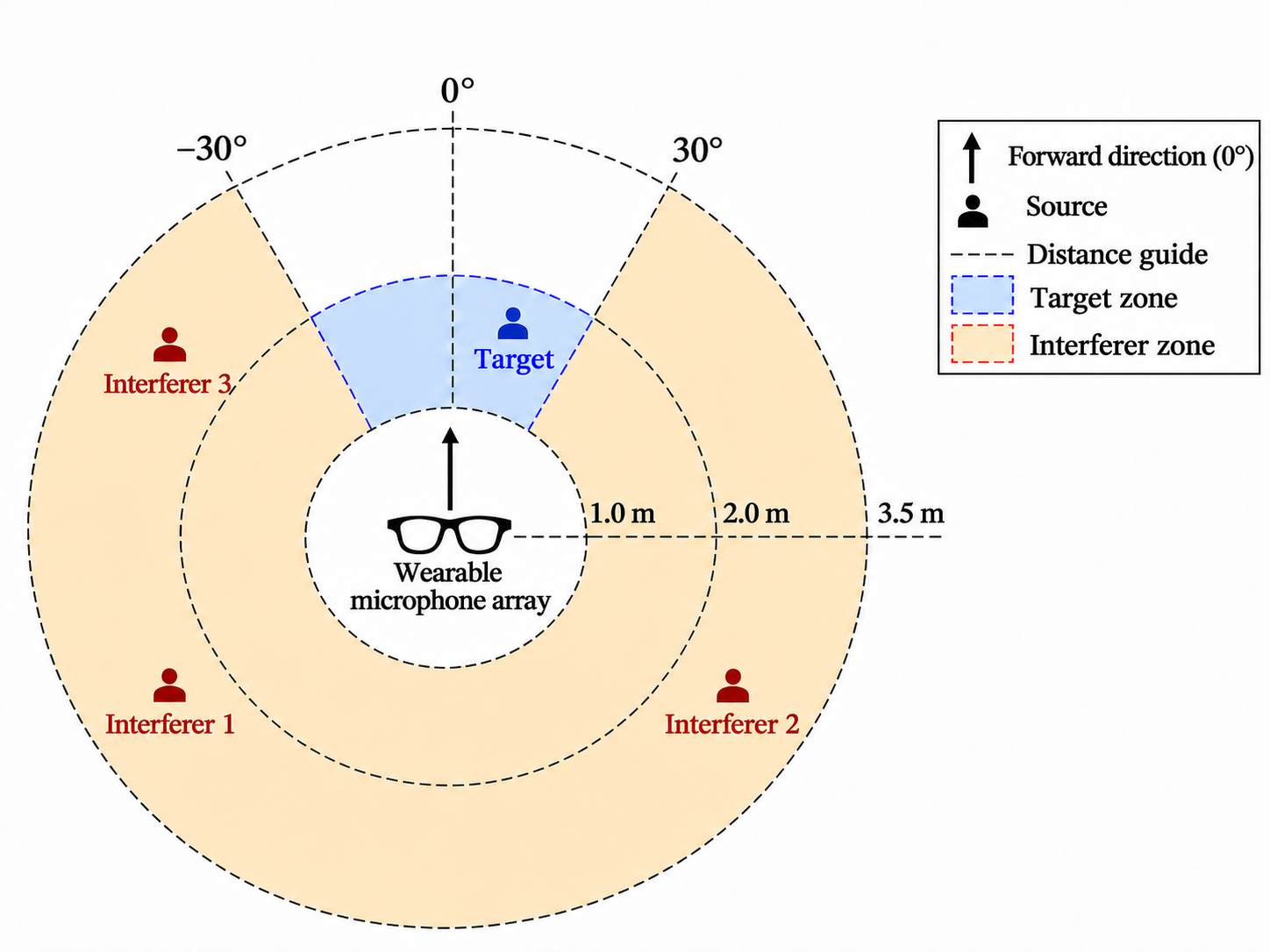}}
\end{minipage}
\caption{Example of the experimental acoustic scene in polar axis, with a frontal target speaker and surrounding interfering speakers.}
\label{fig:experimental_acoustic_scene}
\end{figure}

Experiments are conducted using the MAVe (Multi-channel Audio-Visual Wearable) database \cite{yaffe2026spatialvisualvoice}, a multi-channel audio-visual dataset designed for multi-channel AVSE under low-SNR conditions. MAVe is derived from the moderate-quality release of the GRID corpus \cite{cooke2006audio} and contains synchronized video recordings together with multi-channel audio captured using a configurable microphone array. In our experiments, we use the seven-microphone wearable-array configuration based on the geometry of the Aria glasses shown in Fig.~\ref{fig:aria_v1_microphone_grid}. The dataset comprises simulated multi-speaker reverberant environments with one target speaker and $3$ interfering speakers, as illustrated in Fig.~\ref{fig:experimental_acoustic_scene}, covering various SNRs, reverberation times and multiple room configurations. The target speaker is positioned in front of the Aria glasses array within the assumed camera field of view, while interfering speakers are spatially distributed around the listener outside the camera view. The complete set of database conditions is described in Table~\ref{tab:database_conditions}. For each mixture, clean reverberant target signals and clean non-reverberant target source signals are available for all microphone channels, enabling objective evaluation of both speech enhancement performance and spatial cue preservation. Further details regarding the database generation, validation, and data splits are provided in \cite{yaffe2026spatialvisualvoice}.

\begin{table}[t]
\centering
\caption{Database conditions.}
\footnotesize
\label{tab:database_conditions}
\footnotesize
\setlength{\tabcolsep}{2.5pt}
\renewcommand{\arraystretch}{1.08}
\begin{tabular}{@{}p{0.19\columnwidth}p{0.19\columnwidth}p{0.48\columnwidth}@{}}
\toprule
\textbf{Source} & \textbf{Parameters} & \textbf{Values} \\
\midrule

Target
& \#
& 1 speaker \\
& Distance
& $1.0$--$2.0~\mathrm{m}$ \\
& Azimuth
& $-30^\circ$ to $+30^\circ$ \\
\midrule
Interferers
& \#
& 3 speakers \\
& Distance
& $1.0$--$3.5~\mathrm{m}$ \\
& Azimuth
& All excluding target azimuth\\
\midrule
Room settings
& Room size
& $7{\times}8{\times}3$, $10{\times}8{\times}3$, $12{\times}9{\times}3~\mathrm{m}^3$ \\
& $T_{60}$
& $0.2$ -- $1.0~\mathrm{sec}$ \\
& SNR
& $-10, -5, 0, 5~\mathrm{dB}$ \\

\bottomrule
\end{tabular}
\end{table}

\begin{table}[t]
\centering
\caption{Methods evaluated in the experimental study. ``Spatial'' denotes the multi-channel representation in the spatial stream described in Section~\ref{sec:multimodal_data_streams}. ``Shared'' indicates whether dynamic referencing is used, enabling a single model to be shared across output channels; otherwise, a channel-specific model is used. ``Visual'' indicates the use of visual features. ``Waveform loss'' denotes the waveform-domain training objective, if any.}
\footnotesize
\label{tab:model_variants}
\footnotesize
\setlength{\tabcolsep}{2.5pt}
\renewcommand{\arraystretch}{1.08}
\begin{tabular}{@{}lcccc@{}}
\toprule
\textbf{Name} & \textbf{Spatial} & \textbf{Shared} & \textbf{Visual} & \textbf{Waveform loss} \\
\midrule
Audio-only & IPD & $\checkmark$ & $\times$ & SDR \\
VisualVoice & -- & -- & $\checkmark$ & None \\
SAVSEN (proposed) & IPD & $\checkmark$ & $\checkmark$ & SDR \\
SAVSEN-fullSTFT & STFT & $\checkmark$ & $\checkmark$ & SDR \\
SAVSEN-ChannelSpecific & IPD & $\times$ & $\checkmark$ & SDR \\
SAVSEN-noSDR & IPD & $\checkmark$ & $\checkmark$ & None \\
SAVSEN-SISDR & IPD & $\checkmark$ & $\checkmark$ & SI-SDR \\
% STFT-SAVSEN-noSDR & STFT & $\checkmark$ & $\checkmark$ & None \\
% STFT-audio-only baseline & STFT & $\checkmark$ & $\times$ & SDR \\
\bottomrule
\end{tabular}
\end{table}

% \FloatBarrier
\subsection{Methodology}
\label{sec:methodology}

The models evaluated in the experimental study are summarized in Table~\ref{tab:model_variants}. Architectural differences of the proposed methods variations are described in Section~\ref{sec:variations} and two baselines are considered. First, the single-channel VisualVoice framework \cite{visualvoice_paper} receives the noisy spectrogram of a single microphone together with the target visual features and estimates a complex mask for that channel only. This baseline does not use spatial information. Therefore, VisualVoice is trained using microphone channel 0 only. At inference, the same trained model is applied independently to all microphone channels.
% and is therefore used to evaluate the benefit of multi-channel processing. 
Second, an audio-only baseline removes the visual stream from the proposed model while retaining the same channel-aware IPD spatial representation and SDR waveform reconstruction loss. It provides a direct baseline for assessing the contribution of visual information beyond multi-channel spatial audio processing. 
% The naming is consistent with the result tables.

During training, the visual stream is initialized from pre-trained VisualVoice weights, leveraging rich audio-visual representations learned during large-scale pretraining. Other components are trained with random initialization.

All models are trained using the Adam optimizer with an audio segment length of $2.55\,$sec at a sampling rate of $16\,$kHz. The STFT is computed using a Hann window of $400$ samples, a hop size of $160$ samples, and an FFT size of $512$, resulting in $F=257$ frequency bins and $T=256$ time frames. The microphone array consists of $M=7$ channels. The video is sampled at $25$~fps, resulting in $N=64$ frames per audio segment. The bottleneck feature dimensions are $D_a=512$, $D_s=512$, $V_l=512$, and $V_f=128$. The overall training objective is defined by the loss formulation in Section~\ref{sec:training_objective}, with loss weights $\lambda_1=1.0$, $\lambda_2=1.0$, $\lambda_3=0.01$, and $\lambda_4=0.01$. The cIRM loss is computed as the $\ell_2$ error between the predicted and ground-truth complex masks. Finally, for the BSM reproduction, we use $L=2702$ directions.

\subsection{Results}
\label{sec:results}

\begin{table*}[!t]
\centering
\caption{Measures of SI-SDR, STOI, and PESQ for the microphone signals, averaged over all microphones, across SNR levels. SI-SDR is presented in dB. Values in bold indicate the best score per metric and condition.}
\label{tab:persnr_results_for_proposed_method_mc}
\footnotesize
\resizebox{\textwidth}{!}{%
\begin{tabular}{lcccccccccccc}
\toprule
Model / SNR [dB] & \multicolumn{3}{c}{-10} & \multicolumn{3}{c}{-5} & \multicolumn{3}{c}{0} & \multicolumn{3}{c}{5} \\
 & SI-SDR $\uparrow$ & STOI $\uparrow$ & PESQ $\uparrow$ & SI-SDR $\uparrow$ & STOI $\uparrow$ & PESQ $\uparrow$ & SI-SDR $\uparrow$ & STOI $\uparrow$ & PESQ $\uparrow$ & SI-SDR $\uparrow$ & STOI $\uparrow$ & PESQ $\uparrow$ \\
\midrule
Noisy                   & -10.11 & 0.46 & 1.07 & -5.08 & 0.53 & 1.09 & -0.09 & 0.62 & 1.17 & 4.92 & 0.70 & 1.36 \\
Audio-only              & -2.28 & 0.58 & 1.17 & 1.37 & 0.65 & 1.29 & 4.97 & 0.72 & 1.53 & 8.02 & 0.76 & 1.86 \\
VisualVoice             & -0.92 & \textbf{0.67} & \textbf{1.31} & 2.39 & \textbf{0.71} & \textbf{1.48} & 4.99 & \textbf{0.75} & 1.70 & 7.11 & 0.78 & 1.95 \\
SAVSEN & \textbf{-0.01} & 0.64 & 1.27 & \textbf{3.20} & \textbf{0.71} & 1.44 & \textbf{6.16} & \textbf{0.75} & \textbf{1.71} & \textbf{9.02} & \textbf{0.78} & \textbf{2.03} \\
\bottomrule
\end{tabular}
}
\end{table*}

\begin{table*}[!t]
\centering
\caption{Measures of SI-SDR, STOI, and PESQ for the binaural signals, averaged over the left and right ears, across SNR levels. 
SI-SDR is presented in dB. Values in bold indicate the best score per metric and condition.
}
\label{tab:persnr_results_for_proposed_method_binaural}
\footnotesize
\resizebox{\textwidth}{!}{%
\begin{tabular}{lcccccccccccc}
\toprule
Model / SNR [dB] & \multicolumn{3}{c}{-10} & \multicolumn{3}{c}{-5} & \multicolumn{3}{c}{0} & \multicolumn{3}{c}{5} \\
  & SI-SDR $\uparrow$ & STOI $\uparrow$ & PESQ $\uparrow$ & SI-SDR $\uparrow$ & STOI $\uparrow$ & PESQ $\uparrow$ & SI-SDR $\uparrow$ & STOI $\uparrow$ & PESQ $\uparrow$ & SI-SDR $\uparrow$ & STOI $\uparrow$ & PESQ $\uparrow$ \\

\midrule
Noisy & -10.29 & 0.45 & 1.08 & -5.23 & 0.53 & 1.10 & -0.27 & 0.61 & 1.18 & 4.74 & 0.69 & 1.39 \\
Audio-only & -2.53 & 0.58 & 1.18 & 1.13 & 0.65 & 1.30 & 4.76 & 0.72 & 1.55 & 7.79 & 0.76 & 1.88 \\
VisualVoice & -1.06 & \textbf{0.67} & \textbf{1.33} & 2.30 & \textbf{0.71} & \textbf{1.50} & 4.88 & \textbf{0.75} & \textbf{1.72} & 7.00 & 0.77 & 2.03 \\
SAVSEN & \textbf{-0.16} & 0.64 & 1.28 & \textbf{3.07} & 0.69 & \textbf{1.50} & \textbf{6.01} & \textbf{0.75} & \textbf{1.72} & \textbf{8.84} & \textbf{0.78} & \textbf{2.05} \\

\bottomrule
\end{tabular}
}
\end{table*}

\begin{table*}[!t]
\centering
\caption{Measures of ILD error and IC error for the binaural signals, across SNR levels. ILD is presented in dB. 
Values in bold indicate the best score per metric and condition.
}
\footnotesize
\label{tab:persnr_results_for_proposed_method_binaural_spatial}
\footnotesize
\setlength{\tabcolsep}{4pt}
\begin{tabular*}{\textwidth}{@{\extracolsep{\fill}}lcccccccc@{}}
\toprule
Model / SNR [dB] & \multicolumn{2}{c}{-10} & \multicolumn{2}{c}{-5} & \multicolumn{2}{c}{0} & \multicolumn{2}{c}{5} \\
  & ILD Error $\downarrow$ & IC Error $\downarrow$ & ILD Error $\downarrow$ & IC Error $\downarrow$ & ILD Error $\downarrow$ & IC Error $\downarrow$ & ILD Error $\downarrow$ & IC Error $\downarrow$ \\
\midrule
Noisy & 2.58 & 0.51 & 2.25 & 0.45 & 1.73 & 0.36 & 1.20 & 0.25 \\
Audio-only & 2.34 & 0.30 & 1.87 & 0.24 & 1.29 & 0.17 & 0.93 & \textbf{0.12} \\
VisualVoice & \textbf{1.7} & 0.27 & \textbf{1.37} & \textbf{0.21} & 1.09 & \textbf{0.15} & 0.94 & \textbf{0.12} \\
SAVSEN & 1.81 & \textbf{0.26} & 1.49 & \textbf{0.21} & \textbf{1.07} & \textbf{0.15} & \textbf{0.80} & \textbf{0.12} \\
\bottomrule
\end{tabular*}
\end{table*}

Tables~\ref{tab:persnr_results_for_proposed_method_mc}--\ref{tab:persnr_results_for_proposed_method_binaural_spatial} summarize the performance of SAVSEN relative to the noisy input, VisualVoice, and the audio-only baselines. At the microphone level,  
Table~\ref{tab:persnr_results_for_proposed_method_mc}, SAVSEN consistently improves SI-SDR over the noisy mixture across all SNR conditions. The largest gain is observed at $-10\,$dB, where SI-SDR improves by approximately $10.1\,$dB. This is followed by a gain of approximately $8.3\,$dB at $-5\,$dB. At higher SNR levels, the proposed method also improves SI-SDR relative to the noisy baseline. STOI and PESQ are also improved across all SNR levels relative to the noisy input. Compared with VisualVoice, SAVSEN achieves higher SI-SDR across all SNRs, with the advantage becoming more pronounced as the input SNR increases. At $5\,$dB, SAVSEN reaches $9.02\,$dB SI-SDR, compared to $7.11\,$dB for VisualVoice. The two methods remain close in STOI and PESQ. The comparison with the audio-only baseline isolates the contribution of the visual stream within the same multi-channel framework. SAVSEN achieves higher SI-SDR at every SNR, with a difference of approximately $2\,$dB at $-10\,$dB. The advantage is also reflected in STOI and PESQ, particularly under the more challenging low-SNR conditions. This indicates that visual conditioning provides complementary information when the acoustic observations are strongly degraded. Furthermore, spatial information seems to have a smaller contribution at low SNR, where visual information is probably more useful. 

Table~\ref{tab:persnr_results_for_proposed_method_binaural} presents a similar analysis for the binaural signals. These results follow the same overall trend, showing that the microphone-level improvements are largely retained after binaural reproduction. At $-10\,$dB, SAVSEN improves binaural SI-SDR by more than $9\,$dB relative to the noisy signal, and by approximately $2.4\,$dB relative to the audio-only baseline. Similar gains are observed at the remaining SNRs. STOI and PESQ also improve over the noisy input. Compared to VisualVoice, SAVSEN again provides a larger reconstruction advantage at all SNRs, reaching $8.84\,$dB SI-SDR at $5\,$dB compared to $7.00\,$dB for VisualVoice.

Table~\ref{tab:persnr_results_for_proposed_method_binaural_spatial} presents the binaural spatial measures, showing that SAVSEN improves spatial-cue preservation relative to both the noisy input and the audio-only baseline across all the evaluated SNR levels. Compared with the noisy signals, SAVSEN consistently reduces both ILD and IC errors across the SNR conditions. At $-10\,$dB, the ILD error decreases from $2.58\,$dB for the noisy input to $1.81\,$dB, while the IC error is reduced from $0.51$ to $0.26$. The improvement is consistent in high SNRs as well. SAVSEN also improves over the audio-only baseline in ILD across all SNRs and in IC at the lower SNRs, while matching its IC error at $5\,$dB. VisualVoice achieves slightly lower ILD error than SAVSEN at $-10\,$dB and $-5\,$dB, whereas SAVSEN provides lower ILD error at $0\,$dB and $5\,$dB. For IC, SAVSEN is slightly better at $-10\,$dB and matches VisualVoice at the remaining SNRs. Notably, the ILD error of SAVSEN approaches the just noticeable difference (JND) for ILD, which is about $1\,$dB \cite{yost1988discrimination}, particularly at the higher SNRs, indicating that the remaining ILD deviations are likely to be perceptually small. Overall, these results show that the enhancement gains achieved by SAVSEN are accompanied by improved preservation of the binaural spatial cues required for spatial reproduction.

\subsection{Effect of Interferer Proximity}
\label{sec:interefer_location_study}
To examine how interferer proximity to the target speaker sector affects enhancement performance, we group the test samples according to the interferer closest to that sector. Each sample contributes one selected interferer, whose absolute azimuth is measured relative to the microphone-array front direction, pooling left and right directions. The resulting groups are $[30,60)^\circ$, $[60,90)^\circ$, and $[90,180]^\circ$. We restrict this analysis to the challenging SNRs of $-10\,$dB and $-5\,$dB, where interference has a stronger influence on the acoustic observation. 
% and the contribution of visual information is therefore most relevant to the analysis. 
At higher SNRs, the target speech is more acoustically separable and the interferer location has a smaller effect on enhancement performance. We report SI-SDR improvements over the noisy mixture, averaged across all microphone observations within each group.

Table~\ref{tab:closest_interferer_delta_si_sdr_all_snrs} shows that when the closest interferer is far from the target sector, in $[90,180]^\circ$, all models achieve SI-SDR improvements. In this condition, the audio-only model reaches $7.92\,$dB, VisualVoice reaches $8.33\,$dB, and SAVSEN achieves the highest improvement of $9.48\,$dB. As the interferer moves closer to the target sector, the performance of the audio-only model degrades more noticeably, decreasing to $7.77\,$dB in $[60,90)^\circ$ and to $6.34\,$dB in the nearest $[30,60)^\circ$ group. In contrast, VisualVoice remains comparatively stable across interferer locations, with improvements between $8.27$ and $8.38\,$dB. This behavior is expected as VisualVoice does not explicitly exploit spatial information, making its enhancement performance largely independent of the interferer location. SAVSEN also remains robust as the interferer approaches the target sector, decreasing only from $9.48\,$dB in the farthest group to $8.88\,$dB in the nearest group, while consistently achieving the highest improvement among the evaluated models. Consequently, the advantage of SAVSEN over the audio-only baseline increases from $1.56\,$dB in the farthest group to $2.54\,$dB in the nearest group.

These results suggest that visual information is particularly beneficial when an interferer approaches the target sector, where spatial cues alone provide less separation between the desired and interfering speakers.

% Delta = enhanced minus noisy, in dB. SNR exclusions: [0,5].
\begin{table}[ht]
\centering

\caption{SI-SDR improvements from the noisy observations by closest-interferer azimuth relative to the microphone-array front direction, at low SNRs of $-10\,$dB and $-5\,$dB.}
\label{tab:closest_interferer_delta_si_sdr_all_snrs}
\footnotesize
\setlength{\tabcolsep}{10pt}
\begin{tabular}{@{}lrrr@{}}

\toprule
Model / Azimuth & $[30, 60)^\circ$ & $[60, 90)^\circ$ & $[90, 180]^\circ$\\
\midrule
Audio-only & 6.34 & 7.77 & 7.92 \\
VisualVoice & 8.27 & 8.38 & 8.33 \\
SAVSEN & \textbf{8.88} & \textbf{9.43} & \textbf{9.48} \\
\bottomrule
\end{tabular}

\end{table}

% \FloatBarrier
\begin{table*}[!t]
\centering
\caption{Measures of SI-SDR, STOI, and PESQ for the microphone signals over model architecture variations, across SNR levels. Measures are averaged over all microphones. 
SI-SDR is presented in dB. Bold denotes the best result and italic the second-best result among the evaluated configurations.
}
\footnotesize
\resizebox{\textwidth}{!}{%
\begin{tabular}{lcccccccccccc}
\toprule
Model / SNR [dB] & \multicolumn{3}{c}{-10} & \multicolumn{3}{c}{-5} & \multicolumn{3}{c}{0} & \multicolumn{3}{c}{5} \\
& SI-SDR $\uparrow$ & STOI $\uparrow$ & PESQ $\uparrow$ & SI-SDR $\uparrow$ & STOI $\uparrow$ & PESQ $\uparrow$ & SI-SDR $\uparrow$ & STOI $\uparrow$ & PESQ $\uparrow$ & SI-SDR $\uparrow$ & STOI $\uparrow$ & PESQ $\uparrow$ \\
\midrule
Noisy & -10.11 & 0.46 & 1.07 & -5.08 & 0.53 & 1.09 & -0.09 & 0.62 & 1.17 & 4.92 & 0.70 & 1.36 \\
SAVSEN & \textit{-0.01} & \textbf{0.64} & \textbf{1.27} & \textit{3.20} & \textbf{0.71} & \textbf{1.44} & \textit{6.16} & \textbf{0.75} & \textbf{1.71} & \textbf{9.02} & \textbf{0.78} & \textbf{2.03} \\
SAVSEN-fullSTFT & -0.44 & 0.62 & 1.24 & 2.98 & \textit{0.69} & 1.39 & 6.11 & \textit{0.74} & 1.62 & \textit{9.00} & \textit{0.77} & 1.89 \\
SAVSEN-ChannelSpecific & -0.12 & \textit{0.63} & \textit{1.26} & 3.15 & \textit{0.69} & \textit{1.43} & 6.08 & \textbf{0.75} & \textit{1.68} & 8.94 & \textbf{0.78} & \textit{1.99} \\
SAVSEN-noSDR & -2.18 & 0.62 & 1.22 & 1.15 & \textit{0.69} & 1.36 & 4.43 & \textbf{0.75} & 1.60 & 7.66 & \textbf{0.78} & 1.96 \\
SAVSEN-SISDR & \textbf{0.06} & 0.62 & 1.23 & \textbf{3.36} & 0.68 & 1.38 & \textbf{6.19} & 0.73 & 1.57 & 8.79 & 0.75 & 1.79 \\
\bottomrule
\end{tabular}
}
\label{tab:persnr_results_microphones}
\end{table*}

\begin{table*}[!t]
\centering
\caption{Measures of SI-SDR, STOI, and PESQ for the binaural signals over model architecture variations, across SNR levels. Measures are averaged over the left and right ear signals. 
SI-SDR is presented in dB. Bold denotes the best result and italic the second-best result among the evaluated configurations.
}
\footnotesize
\resizebox{\textwidth}{!}{%
\begin{tabular}{lcccccccccccc}
\toprule
Model / SNR [dB] & \multicolumn{3}{c}{-10} & \multicolumn{3}{c}{-5} & \multicolumn{3}{c}{0} & \multicolumn{3}{c}{5} \\
& SI-SDR $\uparrow$ & STOI $\uparrow$ & PESQ $\uparrow$ & SI-SDR $\uparrow$ & STOI $\uparrow$ & PESQ $\uparrow$ & SI-SDR $\uparrow$ & STOI $\uparrow$ & PESQ $\uparrow$ & SI-SDR $\uparrow$ & STOI $\uparrow$ & PESQ $\uparrow$ \\
\midrule
Noisy & -10.29 & 0.45 & 1.08 & -5.23 & 0.53 & 1.10 & -0.27 & 0.61 & 1.18 & 4.74 & 0.69 & 1.39 \\
SAVSEN & \textit{-0.16} & \textbf{0.64} & \textbf{1.28} & \textit{3.07} & \textbf{0.69} & \textbf{1.50} & 6.01 & \textbf{0.75} & \textbf{1.72} & \textit{8.84} & \textbf{0.78} & \textbf{2.05} \\
SAVSEN-fullSTFT & -0.55 & 0.62 & \textit{1.25} & 2.92 & \textit{0.68} & 1.41 & \textit{6.03} & \textit{0.74} & \textit{1.64} & \textbf{8.90} & \textit{0.77} & 1.92 \\
SAVSEN-ChannelSpecific & -0.47 & \textit{0.63} & \textbf{1.28} & 2.89 & \textbf{0.69} & \textit{1.46} & 5.82 & \textit{0.74} & \textbf{1.72} & 8.66 & \textit{0.77} & \textit{2.02} \\
SAVSEN-noSDR & -2.38 & 0.62 & 1.23 & 1.03 & \textit{0.68} & 1.37 & 4.29 & \textit{0.74} & 1.63 & 7.49 & \textbf{0.78} & 1.98 \\
SAVSEN-SISDR & \textbf{-0.06} & 0.61 & \textit{1.25} & \textbf{3.28} & 0.67 & 1.40 & \textbf{6.10} & 0.72 & 1.61 & 8.72 & 0.75 & 1.84 \\
\bottomrule
\end{tabular}
}
\label{tab:persnr_results_binaural}
\end{table*}

\subsection{Ablation I: Model Architecture Variations}
\label{sec:architecture_study}

This study examines the main design choices of SAVSEN by modifying one component at a time while keeping the remaining configuration unchanged. Tables~\ref{tab:persnr_results_microphones}--\ref{tab:persnr_results_binaural_spatial} report the corresponding results at the microphone-level, and regarding the binaural and spatial measures. The analysis below is organized according to the main architectural design choices of the considered methods.

\begin{table*}[!t]
\centering
\caption{Measures of ILD error and IC error for the binaural signals over model architecture variations, across SNR levels. ILD error is presented in dB. 
Bold denotes the best result and italic the second-best result among the evaluated configurations.
}
\footnotesize
\resizebox{\textwidth}{!}{%
\begin{tabular}{lcccccccc}
\toprule
Model / SNR [dB] & \multicolumn{2}{c}{-10} & \multicolumn{2}{c}{-5} & \multicolumn{2}{c}{0} & \multicolumn{2}{c}{5} \\
& ILD Error $\downarrow$ & IC Error $\downarrow$ & ILD Error $\downarrow$ & IC Error $\downarrow$ & ILD Error $\downarrow$ & IC Error $\downarrow$ & ILD Error $\downarrow$ & IC Error $\downarrow$ \\
\midrule
Noisy & 2.58 & 0.51 & 2.25 & 0.45 & 1.73 & 0.36 & 1.20 & 0.25 \\
SAVSEN & \textit{1.81} & \textbf{0.26} & \textit{1.49} & \textit{0.21} & \textit{1.07} & \textbf{0.15} & 0.80 & \textit{0.12} \\
SAVSEN-fullSTFT & \textbf{1.73} & 0.29 & \textbf{1.40} & 0.23 & \textbf{1.04} & 0.17 & \textbf{0.77} & \textit{0.12} \\
SAVSEN-ChannelSpecific & 2.08 & \textit{0.27} & 1.65 & 0.22 & 1.22 & \textit{0.16} & 0.93 & \textit{0.12} \\
SAVSEN-noSDR & 1.87 & \textbf{0.26} & 1.50 & \textbf{0.20} & \textit{1.07} & \textbf{0.15} & \textit{0.78} & \textbf{0.11} \\
SAVSEN-SISDR & 2.07 & 0.32 & 1.75 & 0.27 & 1.41 & 0.23 & 1.21 & 0.19 \\
\bottomrule
\end{tabular}
}
\label{tab:persnr_results_binaural_spatial}
\end{table*}

\subsubsection{Spatial stream: IPD vs. STFT}
\label{sec:architecture_study_spatial_representation}

SAVSEN uses IPD features in the spatial stream, whereas SAVSEN-fullSTFT replaces them with the real and imaginary components of the full multi-channel STFT. Overall, the two spatial representations yield similar performance with an advantage for the proposed method, SAVSEN, by approximately $0.1$--$0.4\,$dB in SI-SDR across $-10\,$dB, and $-5\,$dB for both the microphone and binaural signals. STOI and PESQ remain nearly unchanged between the two configurations.

A similarly small difference is observed in the spatial measures in Table~\ref{tab:persnr_results_binaural_spatial}. SAVSEN achieves lower IC error than SAVSEN-fullSTFT at $-10\,$dB, $-5\,$dB, and $0\,$dB, while the two configurations are equal at $5\,$dB. In contrast, SAVSEN-fullSTFT achieves slightly lower ILD error across all SNR conditions; for example, at $-10\,$dB, the ILD error decreases from $1.81$ for SAVSEN to $1.73$ for SAVSEN-fullSTFT. These results indicate that the additional spectral information provided by the full complex STFT does not lead to a substantial improvement in either speech enhancement or spatial-cue preservation. IPD is therefore retained in the proposed configuration because it provides an explicit and compact representation of inter-channel spatial relationships and maintains a clear separation between the spectral information processed by the audio stream and the spatial information processed by the spatial stream. The results suggest that the additional information contained in the full-STFT representation does not provide an overall performance gain to motivate its use over the more structured IPD representation.

\subsubsection{All-channel vs. channel-specific models}
\label{sec:architecture_study_reference_strategy}

The proposed SAVSEN model employs dynamic reference-channel selection, allowing a single shared model to enhance all microphone channels. SAVSEN-ChannelSpecific instead trains a separate model for each output channel. The dynamic reference-channel strategy outperforms or matches the channel-specific strategy in the speech-enhancement metrics. At $-10\,$dB, for example, SAVSEN achieves $-0.16\,$dB SI-SDR compared with $-0.47\,$dB for SAVSEN-ChannelSpecific, and at $-5\,$dB the corresponding values are $3.07\,$dB and $2.89\,$dB. Similar trends are observed after binaural reproduction.

Table~\ref{tab:persnr_results_binaural_spatial} shows that SAVSEN-ChannelSpecific produces higher ILD error across all SNR conditions, while its IC error is slightly higher at the lower SNRs and equal to SAVSEN at $5\,$dB. These results indicate that channel-specific training does not provide a performance advantage in the present configuration, and requires a separate network for each microphone channel. Dynamic referencing therefore enables a single shared model to operate across all channels without sacrificing enhancement or spatial performance.

\subsubsection{Waveform loss: SDR, SI-SDR, and No Waveform Loss}
\label{sec:architecture_study_waveform_objective}

The effect of the waveform objective is evaluated by comparing the SDR loss used in SAVSEN with SAVSEN-noSDR and SAVSEN-SISDR. Removing the waveform loss substantially reduces SI-SDR. At $-10\,$dB, microphone SI-SDR decreases from $-0.01\,$dB for SAVSEN to $-2.18\,$dB for SAVSEN-noSDR, while STOI and PESQ remain relatively close. This indicates that waveform-domain supervision contributes primarily to reconstruction accuracy.

In contrast, replacing SDR with SI-SDR directly improves the metric being optimized. SAVSEN-SISDR achieves the highest SI-SDR at $-10$, $-5$, and $0\,$dB in both the microphone and binaural evaluations. However, this improvement is accompanied by substantially larger spatial errors. At $-10\,$dB, for example, its ILD and IC errors are $2.07$ and $0.32$, compared with $1.81$ and $0.26$ for SAVSEN. This demonstrates a trade-off between waveform reconstruction and spatial-cue preservation. The behavior of SAVSEN-SISDR is also consistent with the scale-invariant formulation of SI-SDR, which does not penalize overall amplitude scaling. Such scaling is less important for SI-SDR itself but can alter relative channel amplitudes and consequently spatial cues such as ILD.

The opposite trend is observed for SAVSEN-noSDR, which achieves the lowest IC errors across all SNR conditions despite its poorer SI-SDR. Yet, the ILD error does not follow the same trend, where SAVSEN achieves slightly better or equal results. The SDR objective provides a balanced compromise between reconstruction accuracy and spatial fidelity.

Overall, the architectural variants improve different aspects of performance, but none provides a consistent advantage across speech reconstruction, perceptual quality, model complexity, and spatial-cue preservation. The proposed SAVSEN configuration achieves best or second-best performance across most of the evaluated metric and SNR conditions. Specifically, IPD provides an explicit and compact spatial representation, dynamic referencing allows one shared model to operate across all microphone channels, and the SDR waveform objective improves reconstruction while avoiding the larger spatial degradation observed with direct SI-SDR optimization.

\subsection{Ablation II: Target-Direction Diversity}
\label{sec:speaker_location_study}

In the main experimental configuration, the target-speaker azimuth is randomly sampled within the frontal sector from $-30^\circ$ to $30^\circ$ across training examples. Consequently, the model is exposed to variation in the target direction rather than to a single fixed spatial configuration during training. Ablation study II examines the importance of this directional diversity by removing it from the training data. Specifically, we construct a controlled configuration in which the target speaker is fixed at $0^\circ$ relative to the microphone array's frontal direction for all training examples, while the interfering speakers are positioned in the rear half-plane. Thus, the ablated models are trained using a single target direction instead of the range of target locations used for the proposed SAVSEN configuration.

To evaluate the sensitivity induced by this fixed-direction training, the controlled models are tested with the target positioned at $0^\circ$, $20^\circ$, $40^\circ$, and $70^\circ$. The room, SNR, reverberation, and interferer-placement conditions are otherwise kept unchanged. Table~\ref{tab:ablation_target_relative_azimuth_delta_si_sdr} reports the SI-SDR improvement relative to the noisy mixture. Models marked with an asterisk are trained using the fixed-$0^\circ$ configuration, while SAVSEN denotes the proposed model trained with target azimuths distributed over $-30^\circ$ to $30^\circ$ as described in Table~\ref{tab:database_conditions}.

The fixed-direction multi-channel models perform best when the test geometry remains close to the one observed during training and degrade progressively as the target moves away from the trained direction. SAVSEN$^{*}$ achieves an SI-SDR improvement of $6.56\,$dB at the matched $0^\circ$ condition, which decreases to $5.72\,$dB at $20^\circ$ and $3.06\,$dB at $40^\circ$, before falling to $-3.5\,$dB at $70^\circ$. Audio-only$^{*}$ shows an even stronger sensitivity to the same mismatch, decreasing from $6.16\,$dB at $0^\circ$ to $3.87\,$dB at $20^\circ$, $-2.84\,$dB at $40^\circ$, and $-11.36\,$dB at $70^\circ$. The difference between the two fixed-direction multi-channel models indicates that visual conditioning reduces, but does not eliminate, the dependence on the spatial configuration observed during training. In contrast, VisualVoice$^{*}$ remains nearly constant across target directions, with improvements of approximately $4.5\,$dB, consistent with its lack of reliance on multi-channel spatial features.

Training SAVSEN with target directions distributed over the frontal sector substantially reduces this sensitivity. The proposed model achieves SI-SDR improvements of $7.33\,$dB and $7.44\,$dB at $0^\circ$ and $20^\circ$, respectively, and retains a $5.53\,$dB improvement at $40^\circ$, slightly outside the target range observed during training. Even at $70^\circ$, the proposed model still provides a positive improvement of $0.62\,$dB, remaining more robust than both fixed-direction multi-channel models, which degrade to negative SI-SDR improvements under the same mismatch. These results show that target-direction diversity during training improves robustness to changes in speaker position, while visual conditioning provides an additional source of target information when the learned spatial configuration is mismatched.

% Ablation target azimuth summary tables. Values are improvements over the Noisy row from each corresponding ModelComparison/overall_results.tex.
\begin{table}[ht]
\centering
\caption{Measure of SI-SDR improvements compared to the noisy observations for target azimuth direction relative to the microphone-array front direction. Models marked with an $^{*}$ are trained using the controlled configuration (i.e., target location fixed at $0^\circ$ and the interfering speakers positioned behind the array).}
\label{tab:ablation_target_relative_azimuth_delta_si_sdr}

\footnotesize
\setlength{\tabcolsep}{10pt}
\renewcommand{\arraystretch}{1.1}

\begin{tabular}{lrrrr}
\toprule
Model & 0$^\circ$ & 20$^\circ$ & 40$^\circ$ & 70$^\circ$ \\
\midrule
Audio-only$^{*}$ & 6.16 & 3.87 & -2.84 & -11.36 \\
VisualVoice$^{*}$ & 4.37 & 4.57 & 4.41 & \textbf{4.48} \\
SAVSEN$^{*}$ & 6.56 & 5.72 & 3.06 & -3.50 \\
SAVSEN & \textbf{7.33} & \textbf{7.44} & \textbf{5.53} & 0.62 \\
\bottomrule
\end{tabular}
\end{table}

\section{Conclusion}
\label{sec:conclusion}

This work introduces SAVSEN, a multi-channel AVSE framework designed for spatial audio with wearable microphone arrays. The proposed method combines spectral information from a selected microphone channel, spatial information derived from the full microphone array, and target-speaker visual features. The design strategy enables a single shared model to reconstruct the target signal at all microphone channels, preserving the multi-channel representation required for subsequent binaural reproduction.

Experimental evaluation on the seven-microphone MAVe database demonstrated consistent speech enhancement across all evaluated SNR conditions while preserving the spatial information required for binaural reproduction. SAVSEN improves SI-SDR relative to the noisy input and shows a clear advantage over the audio-only baseline in low SNRs, highlighting the contribution of visual conditioning under severe acoustic interference. Importantly, these enhancement gains are achieved without degrading the spatial cues represented by ILD and IC.

Two ablation studies are presented to further examine the behavior of the proposed framework. The first investigates architectural variations, including the spatial representation, shared versus channel-specific processing, and waveform loss, and highlights the trade-offs between enhancement performance, spatial-cue preservation, and model complexity. Overall, the proposed SAVSEN configuration achieves effective speech enhancement with faithful preservation of spatial information in a compact shared-model framework. The second study examines the effects of interferer proximity and target-direction mismatch. The results show that visual information is particularly valuable when spatial separation becomes less reliable, while training over a broader range of target directions improves robustness to directional mismatch. Together, these findings demonstrate the benefit of combining multi-channel audio with target-speaker visual features while emphasizing the importance of jointly considering speech enhancement performance and spatial fidelity in AVSE systems for spatial audio processing.

\begingroup
\emergencystretch=2em
\Urlmuskip=0mu plus 1mu
\bibliographystyle{IEEEtran}
\bibliography{refs}
\endgroup
% \bibliography{strings,refs}

% \newpage

\vfill
\end{document}